\pdfoutput=1
\documentclass[final,5p,times,twocolumn,authoryear]{elsarticle}

\usepackage[T1]{fontenc}
\usepackage[utf8]{inputenc}
\usepackage{amsmath,amssymb}
\usepackage{graphicx}
\usepackage{booktabs}
\usepackage{array}
\usepackage{tabularx}
\usepackage{microtype}
\usepackage{url}
\usepackage{placeins}
\usepackage{dblfloatfix}
\usepackage{xcolor}
\usepackage{fancyhdr}
\usepackage{lastpage}
\usepackage{hyperref}

\definecolor{linkblue}{RGB}{0,51,204}
\hypersetup{colorlinks=true,linkcolor=linkblue,citecolor=linkblue,urlcolor=linkblue,filecolor=linkblue}

\newcommand{\papertitle}{Remeasuring Extreme Galaxy Sizes in Euclid Q1}
\newcommand{\paperauthors}{Gabriel Fernandes Carvalho and Enzo Porto Brasil}
\newcommand{\runningauthors}{Carvalho and Brasil}
\newcommand{\doi}[1]{DOI: \href{https://doi.org/#1}{\nolinkurl{#1}}}
\newcommand{\Prob}{\mathbb{P}}
\newcommand{\Msun}{\mathrm{M}_\odot}
\renewcommand{\Re}{R_{\mathrm e}}
\newcommand{\rP}{r_{\mathrm P}}
\newcommand{\rh}{r_{50}}

\newtheorem{proposition}{Proposition}
\DeclareMathOperator{\med}{med}
\DeclareMathOperator*{\argmin}{arg\,min}
\newcommand{\cand}{\mathrm{cand}}
\newcommand{\contr}{\mathrm{contr}}

\newcolumntype{L}{>{\raggedright\arraybackslash}X}
\newcolumntype{Y}{>{\centering\arraybackslash}X}

\fancypagestyle{plain}{
    \fancyhf{}

    \fancyhead[R]{%
        \footnotesize\itshape
        \papertitle
    }

    \fancyfoot[R]{%
        \footnotesize
        \thepage/\pageref*{LastPage}
    }

}

\newcommand{\tablecaptionskips}{\setlength{\abovecaptionskip}{0pt}\setlength{\belowcaptionskip}{5pt}}

\makeatletter
\AtBeginDocument{\hypersetup{%
  linkcolor=linkblue,citecolor=linkblue,urlcolor=linkblue,
  filecolor=linkblue,
  pdftitle={\papertitle},
  pdfauthor={\paperauthors},
  pdfkeywords={aperture photometry; galaxy structure; generalized Pareto distribution; informative missingness; partial identification; survey imaging}}}
\let\ps@pprintTitle\ps@plain
\newlength{\absmargin}
\renewenvironment{abstract}{\global\setbox\absbox=\vbox\bgroup
  \hsize=\textwidth%
  \leftskip=\absmargin\rightskip=\absmargin
  \noindent\unskip\textbf{\@elsarticleabstitle}%
  \par\medskip\noindent\unskip\ignorespaces}
 {\par\egroup}
\g@addto@macro\keyword{\leftskip=\absmargin\rightskip=\dimexpr\absmargin\relax plus 1fil\relax\ignorespaces}
\AddToHook{shipout/before}{\ifnum\value{page}=1 \global\hoffset=3mm \else\global\hoffset=0pt \fi}
\makeatother
\fancypagestyle{opening}{\fancyhead{}}
\begin{document}

\raggedbottom

\begin{frontmatter}
\title{\textbf{\papertitle}}
\author[aff]{Gabriel Fernandes Carvalho\fnref{eq}}
\author[aff]{Enzo Porto Brasil\fnref{eq}\corref{cor1}}
\fntext[eq]{Both authors contributed equally to this work.}
\cortext[cor1]{\raggedright Corresponding author: Enzo Porto Brasil, enzoportobrasil@gmail.com}
\address[aff]{Independent researchers, Brazil}
\begin{abstract}
Wide surveys list fitted sizes for millions of galaxies, and the most extreme entries can be rare objects or poor fits. Do these galaxies still look large in the images? From 680,087 galaxies in the first Euclid quick release we draw 240 candidates in the upper 2\% of catalog size at fixed stellar mass and redshift, and match each to a control of typical size. We remeasure all of them with circular apertures. Both radii are available for 188 pairs, and the candidate is larger in 187. Below the 50 highest ranks of each field, the 95\% lower limit for the median size ratio is about 1.8, whatever the missing measurements would have been. In the top 50 the catalog ratio is 6.47 and the images give 2.16. Simulations show that the aperture would return only 2.4 to 2.7 even if every fit were exact, so the images cannot settle the most extreme radii. A strict quality rule turns the fitted tail index from positive to negative, and random thinning with the same size dependence reproduces most of this change. The rule rejects 100 candidates, yet 68 of the 69 that we can compare are larger than their controls.
\end{abstract}
\begin{keyword}
aperture photometry \sep galaxy structure \sep generalized Pareto distribution \sep informative missingness \sep partial identification \sep survey imaging
\end{keyword}
\end{frontmatter}
\thispagestyle{opening}

\section{Introduction}\label{sec:intro}
The Euclid space telescope is imaging about a third of the sky at a resolution finer than 0.2 arcsec in the VIS band \citep{euclidmellier2025}. Its first quick release (Q1) opened three deep fields in March 2025 \citep{euclidq1aussel2026}. The first part of Data Release 1 (DR1-Foundation), published on 12 November 2026, covers roughly 1900 square degrees of the Euclid Wide Survey \citep{euclidaussel2026dr1}. Catalogs on this scale are often read by sorting. One ranks galaxies by a measured property and studies the top of the list, where one might find rare objects such as giant low surface brightness disks \citep{saburova2023}.

The top of a list is also where measurement errors collect. Galaxy sizes usually come from fitting a S\'ersic profile \citep{grahamdriver2005}, and the fitted radius depends on the sky level, the neighbors and the assumed model \citep{haussler2007,bernardi2014}. In the Dark Energy Survey, \citet{everett2022} inserted synthetic galaxies into real images and found that nearby sources could inflate their fitted sizes. In Q1, \citet{euclidq1quilley2026} inspected fits at both extremes of the ratio of effective radius to isophotal semimajor axis and found badly masked stars, cosmic rays and poorly separated neighbors. When large objects are rarer than smaller ones, selecting the largest fitted values can favor positive measurement errors \citep{eddington1913}. \citet{taghizadehpopp2012} applied extreme value models to the brightest galaxies and \citet{waizmann2012} to the most massive clusters, and any fitted tail rests on the quality of the measured extremes. In galaxy anomaly searches, human ratings can help filter out artifacts \citep{lochner2021,etsebeth2024}.

This paper asks two questions about the upper 2\% of galaxy sizes in Q1, the only release used here. Do galaxies with extreme catalog sizes still look larger than their matched controls when their light is added up directly on the images? How does filtering the catalog change the upper tail of the size distribution? For the first we measure 240 pairs. Each has a candidate, whose catalog size is extreme for its mass and redshift, and a control, a galaxy of typical size with nearly the same mass and redshift. We report limits that stay valid whatever the missing radii would have been, and simulate what the same measurement would give if the catalog were exact. For the second we show that a quality rule changes the distribution of sizes in the tail only through the fraction of galaxies it keeps at each size, and we use the images to check which galaxies it discards. All measurements use Q1.

\begin{figure*}[!tp]
\centering
\includegraphics[trim=0 3 0 8,width=\linewidth]{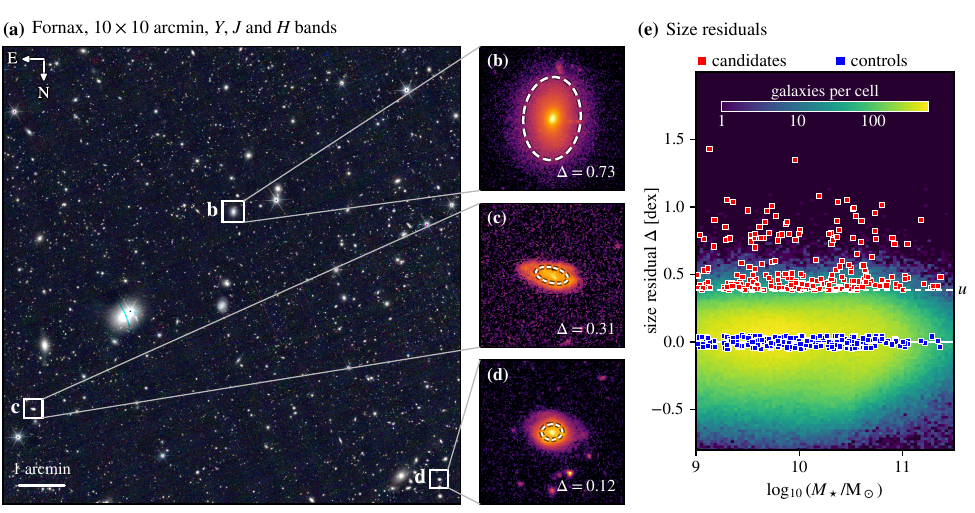}
\caption{Selection of the candidates and their controls. (a) Near infrared view of part of the Fornax field, with a cyan detector artifact beside the bright galaxy. The compass gives the orientation of the four images, with south up and east to the left. (b--d) Visible images, 60 kpc on a side, of three galaxies with similar mass and redshift; only (b) is above the threshold. Dashed ellipses enclose half of the fitted light. (e) Size residual $\Delta$ against stellar mass for all 680,087 galaxies, with color for the number per cell, darkest where empty. The dashed line is the threshold $u$ and the solid line is the median relation. Squares mark the galaxies we remeasure, 240 candidates in red and their 240 controls in blue.}\label{fig:data}
\end{figure*}

\section{Galaxies, sizes and matched pairs}\label{sec:data}
The Fornax, North and South deep fields are considered in this study, each analyzed separately. A deep field is a region that Euclid observes many times to reach fainter sources, and Q1 contains its first images. Radii come from S\'ersic fits to the visible images \citep{romelli2026,euclidq1quilley2026}, and stellar masses $M_\star$ and photometric redshifts $z$ from the Q1 pipeline \citep{tucci2026}. After cuts on magnitude ($I_E<23$), redshift ($0.1\le z\le1$), mass ($9\le\log_{10}M_\star/\Msun\le11.5$) and catalog flags, listed in the supplement, there remain 128,422 galaxies in Fornax, 207,396 in North and 344,269 in South, 680,087 in total.

\citet{shen2003} showed that galaxies grow larger with stellar mass, and \citet{vanderwel2014} found that, at fixed mass, they tend to be smaller at higher redshift. A galaxy can therefore be called unusually large only in comparison with others of the same $M_\star$ and $z$. Let $x=\log_{10}(M_\star/\Msun)-10$ and $h=\log_{10}(1+z)$. In each field we model the conditional median of $\log_{10}\Re$, with $\Re$ in kiloparsecs (kpc; one is about 3260 light years), by
\begin{equation}
m(x,z)=\beta_0+\beta_1x+\beta_2x^2+\beta_3h+\beta_4xh+g(x,z).
\label{eq:median}
\end{equation}
The coefficients come from an ordinary least squares regression on the covariate vector $\mathbf{w}_i=(1,x_i,x_i^2,h_i,x_ih_i)^{\top}$ of galaxy $i$,
\begin{equation*}
\hat\beta=\argmin_{\beta}\sum_{i}\bigl(\log_{10}R_{\mathrm e,i}-\mathbf{w}_i^{\top}\beta\bigr)^{2} .
\end{equation*}
The term $g$ then interpolates the median residual of this fit in cells of mass and redshift. It absorbs the remaining curvature and recenters $m$ on the median within each cell, in the spirit of parametrically guided smoothing \citep{fan2009}. With the fitted $m$, the size residual $\Delta_i$ and the threshold $u$ are
\begin{equation}
\Delta_i=\log_{10}R_{\mathrm e,i}-m(x_i,z_i),\qquad u=\hat F_\Delta^{-1}(0.98),
\label{eq:delta}
\end{equation}
with $\hat F_\Delta$ the empirical distribution of $\Delta$ in each field. The three thresholds lie between 0.383 and 0.386 dex (units of decimal logarithm), a factor of 2.4 above the median size, and leave 2569 galaxies in the tail in Fornax, 4148 in North and 6886 in South (online Table S1; Figure~\ref{fig:data}e).

The three galaxies in Figure~\ref{fig:data}b--d have nearly the same mass and redshift, and only (b) lies above the Fornax threshold. In each field we draw 20 candidates at random, without replacement, from the 50 largest residuals, called the top 50 from here on, and 60 from the rest of the tail. Each control has a typical size, $|\Delta|<0.05$, in the same field. Among the galaxies within 0.10 dex of the candidate in mass and 0.05 in redshift, we take the one that minimizes $(\delta x/0.10)^2+(\delta z/0.05)^2$, where $\delta x$ and $\delta z$ are the differences within the pair, and catalog order breaks ties. The largest differences in the 240 pairs are 0.0146 dex and 0.010. All pairs were fixed before any image was retrieved. Because the top 50 is sampled more heavily, pooled counts describe these 240 pairs and not the whole tail.

\begin{figure*}[!tp]
\centering
\includegraphics[trim=0 2 0 4,width=\linewidth]{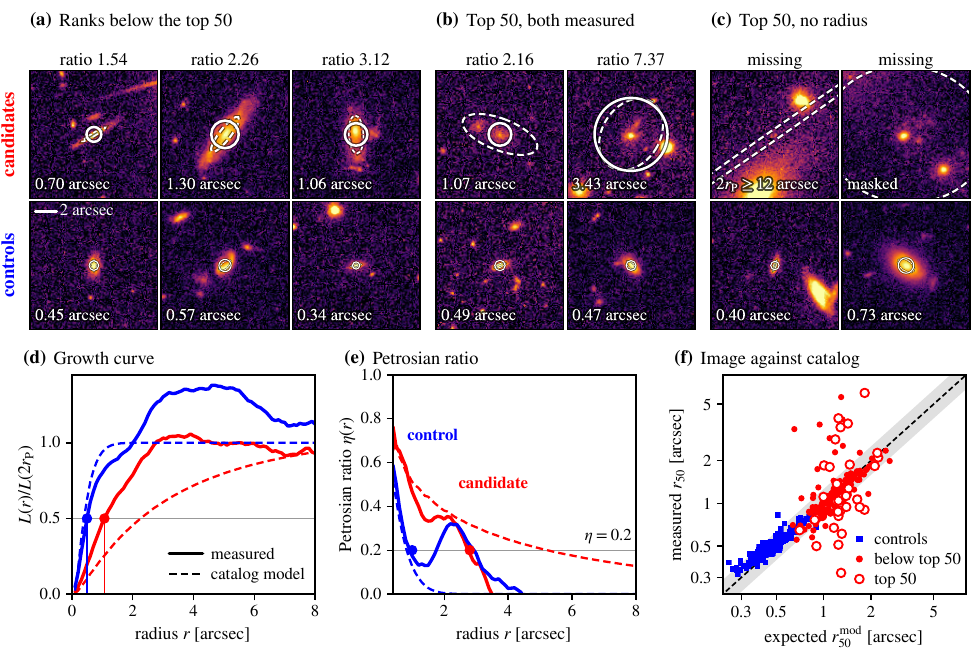}
\caption{Radii measured on the images, compared with the catalog. (a--c) Candidates (top) and their controls (bottom), 12 arcsec on a side. Pairs in (a) and (b) sit at fixed quantiles of the measured size ratio, candidate over control. Solid circles show the measured $\rh$, with its value in arcsec, and dashed ellipses the catalog fit. In (c) are the largest $\Delta$ without a usable radius, because $2\rP$ reaches our limit of 12 arcsec or because neighbors are masked. (d, e) Growth curve and Petrosian ratio for the first pair in (b). Red denotes the candidate and blue the control. Solid lines show the measurements and dashed lines the noiseless catalog models. (f) Measured radius against the radius expected if the catalog were exact, for the 426 galaxies with usable measurements. The band is $\pm0.1$ dex around equality (dashed).}\label{fig:aperture}
\end{figure*}

\section{A second radius from the image}\label{sec:aperture}
The catalog radius belongs to a fitted profile that continues beyond the light visible in the image. A circular aperture stops at a finite radius, and it misses more of the light when the profile is concentrated \citep{graham2005petro}. We therefore apply one aperture measurement to the galaxies and to images of their fitted profiles.

For each galaxy we take the public visible image around the catalog position, with pixels of 0.1 arcsec \citep{mccracken2026}. We subtract the median sky between 14 and 19 arcsec and mask neighbors that are detected separately. Rings of width $\delta=0.1$ arcsec divide the image around the galaxy. Let $A_k$ be the number of pixels in the $k$th ring and $\bar I_k$, where $I$ stands for surface brightness, the mean of its unmasked pixels, taken as zero when the whole ring is masked. We adapt the surface brightness ratio introduced by \citet{petrosian1976}. The cumulative flux $L(r)$ inside radius $r$ and the ratio $\eta(r)$ are
\begin{equation}
L(r)=\sum_{k:\,k\delta\le r}A_k\bar I_k ,\qquad
\eta(r)=\frac{L(1.25r)-L(0.8r)}{(1.25^2-0.8^2)\,L(r)} .
\label{eq:petro}
\end{equation}
In the annular definition of \citet{blanton2001}, $\eta$ compares the mean surface brightness in a ring around $r$ with the mean inside $r$. We interpolate $L$ linearly between ring edges. In our implementation, the Petrosian radius $\rP$ is the first radius on the grid at which $\eta$ falls below 0.2, and the half light radius $\rh$ is the first radius that holds half of the flux inside $2\rP$,
\begin{equation}
\begin{aligned}
\rP&=\min\{r:\eta(r)<0.2\},\\
\rh&=\min\bigl\{r:L(r)\ge\tfrac12L(2\rP)\bigr\}.
\end{aligned}
\label{eq:r50}
\end{equation}
The threshold and aperture follow the Sloan survey convention. It needs no profile model and adapts to each galaxy. A radius is missing when the image is unavailable or cut, when masks cover 30\% of the aperture, when $2\rP$ reaches 12 arcsec, or when the flux inside 8 arcsec is not positive. Figure~\ref{fig:aperture}c shows two such cases. For the first candidate $\eta$ falls below 0.2 only at 8.5 arcsec, so the aperture would need a radius of 17 arcsec. For the second, masks cover 33\% of the aperture. In Figure~\ref{fig:aperture}d the curve of the control rises above one because light beyond $2\rP$ still enters $L$, and in Figure~\ref{fig:aperture}e its $\eta$ crosses 0.2 more than once, which is why Equation~(\ref{eq:r50}) takes the first crossing.

\begin{figure*}[!tp]
\centering
\includegraphics[trim=0 5 0 5,width=\linewidth]{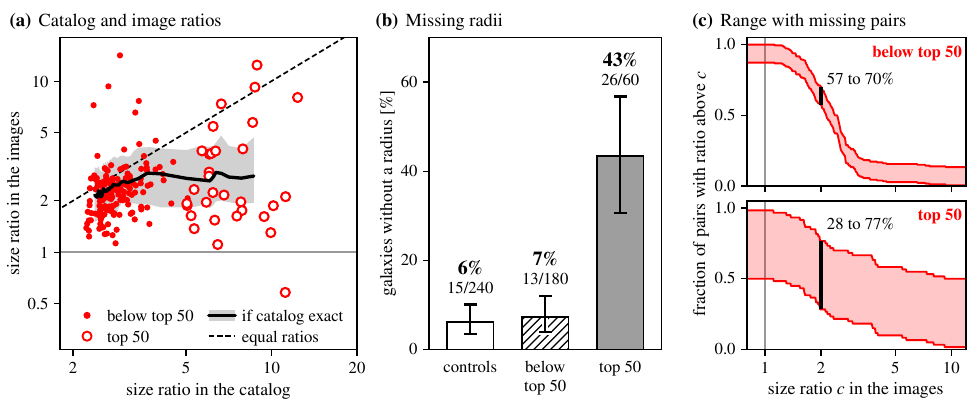}
\caption{Size ratios of the pairs and missing radii. (a) Size ratio in the images against size ratio in the catalog for the 188 complete pairs, where the top 50 is that of each field. The black line and grey band are the median and central 68\% of the ratios expected if every catalog fit were exact, with brightness set inside 1 arcsec. (b) Share of controls, and of candidates below and inside the top 50, that have no usable radius, with 95\% intervals. (c) Fraction of the 180 and 60 pairs with ratio above $c$. The band covers every possible value of the missing pairs, and the black bar and label give its limits at $c=2$.}\label{fig:pairs}
\end{figure*}

The two radii differ by construction. $\Re$ follows the long axis of an ellipse and extends the fit to infinity, while the aperture is circular and loses light that is fainter than the noise. To compare them on equal terms we ask what the aperture would return if the catalog entry were exact. Adapting the injection strategy of \citet{everett2022}, we insert model galaxies into real survey images. For a S\'ersic profile at elliptical radius $R$ \citep{grahamdriver2005},
\begin{equation}
I(R)=I_{\mathrm e}\exp\bigl\{-b_n\bigl[(R/\Re)^{1/n}-1\bigr]\bigr\},
\label{eq:model}
\end{equation}
where the index $n$ sets the concentration and $b_n$ is fixed so that $\Re$ encloses half of the light. Each model takes the fitted radius, axis ratio and index, with its axes along the pixel grid, and is blurred by a circular Gaussian of full width 0.16 arcsec at half maximum, which approximates the point spread function. Its brightness $I_{\mathrm e}$ is set by the light observed inside 1 arcsec, available for 474 of the 480 galaxies. An alternative version takes the total flux of the fit from the catalog. We add each model to 20 backgrounds and measure each sum with Equations~(\ref{eq:petro}) and~(\ref{eq:r50}). A background is the image of a control from the same field, shifted cyclically by half of its width and height, which moves the control to the corners. Let $r_{50,ik}^{\mathrm{sim}}$ be the radius measured when the model of galaxy $i$ is added to background $k$, and $\mathcal V_i$ the set of backgrounds for which this radius is usable. The expected radius $r_{50,i}^{\mathrm{mod}}$ and the departure $E_i$ of the measured radius from it are
\begin{align*}
\log_{10}r_{50,i}^{\mathrm{mod}}&=\med\bigl\{\log_{10}r_{50,ik}^{\mathrm{sim}}:\,k\in\mathcal V_i\bigr\},\\
E_i&=\log_{10}r_{50,i}-\log_{10}r_{50,i}^{\mathrm{mod}},
\end{align*}
and $E_i$ is near zero when image and catalog agree. All 426 galaxies in Figure~\ref{fig:aperture}f have at least eight usable backgrounds. There $E_i=0$ is the dashed line, and galaxies larger than expected lie above it. For the ratio expected in a group of pairs we draw one of the 20 backgrounds at random for each pair, take the median ratio over the pairs with two usable simulated radii, and repeat 4000 times. The central 95\% of these medians is the range that we quote (online Appendix D).

\section{Statistical methods}\label{sec:methods}
\subsection{Paired contrasts with missing members}
Each field has two strata, the top 50 and the rest of the tail. Each galaxy of a stratum forms a pair with its control, which gives $N$ pairs, and we measure a random sample of $n$ of them. For pair $j$ define the log size ratio and, over the $N$ pairs of the stratum, its median,
\begin{equation}
D_j=\log_{10}\!\left(\frac{r_{50,j}^{\,\cand}}{r_{50,j}^{\,\contr}}\right),\qquad
\theta=\med(D_1,\dots,D_N).
\label{eq:contrast}
\end{equation}
The candidate is larger when $D_j>0$, and $10^{\theta}$ is a typical size ratio. We write $\hat\theta$ for the sample median. If a radius is missing, $D_j$ has a value that we do not observe. Radii are lost more often in the top 50, where 26 of the 60 sampled candidates lack one, compared with 13 of the other 180 (Figure~\ref{fig:pairs}b). Our limits do not assume that radii are missing at random. For simple random sampling without replacement \citep{cochran1977}, we combine an order statistic interval for the finite population median \citep{thompson1936,sedransk1978} with worst case bounds for quantiles when some observations are missing \citep{manski2003,vazquezalvarez1999}.

\begin{table*}[!tp]
\centering
\footnotesize\tablecaptionskips
\caption{Size ratio between candidates and controls measured on the images. Complete pairs have both radii. The lower bound is a one sided 95\% limit for the share of pairs of the stratum in which the candidate is larger, from the hypergeometric distribution and with missing pairs counted against the candidate. The sample range covers every possible value of the missing pairs, and the 95\% interval adds sampling error through Proposition~\ref{prop:interval}.}\label{tab:pairs}
\setlength{\tabcolsep}{4.4pt}
\begin{tabular*}{\linewidth}{@{\extracolsep{\fill}}llcccccc@{}}\toprule
 & & & \multicolumn{2}{c}{Candidate larger} & \multicolumn{3}{c}{Median size ratio}\\\cmidrule(lr){4-5}\cmidrule(l){6-8}
Stratum & Field & Complete & Count & Lower bound & Observed & Sample range & 95\% interval\\\midrule
Below top 50 & Fornax & 55/60 & 55 & 0.83 & 2.29 & $[2.19,\,2.41]$ & $[1.98,\,2.53]$\\
 & North & 52/60 & 52 & 0.77 & 2.23 & $[2.13,\,2.34]$ & $[1.81,\,2.54]$\\
 & South & 50/60 & 50 & 0.73 & 2.28 & $[2.06,\,2.51]$ & $[1.80,\,2.71]$\\[2pt]
Top 50 & Fornax & 14/20 & 13 & 0.50 & 2.49 & $[1.90,\,3.76]$ & $[0.58,\,9.23]$\\
 & North & \phantom{0}9/20 & \phantom{0}9 & 0.30 & 1.97 & $(0,\,\infty)$ & $(0,\,\infty)$\\
 & South & \phantom{0}8/20 & \phantom{0}8 & 0.26 & 2.03 & $(0,\,\infty)$ & $(0,\,\infty)$\\\bottomrule
\end{tabular*}
\end{table*}

\begin{proposition}\label{prop:interval}
\postdisplaypenalty=10000
Draw $n$ pairs by simple random sampling without replacement from a stratum of $N$ pairs with median $\theta$. Suppose that $m$ of the sampled contrasts are unobserved, for any reason, and let $D_{(1)}\le\dots\le D_{(n-m)}$ be the others, with $D_{(i)}=-\infty$ for $i\le0$ and $D_{(i)}=+\infty$ for $i>n-m$. If $H$ is hypergeometric, counting the successes in $n$ draws from $N$ units of which $\lceil N/2\rceil$ are successes, then for every integer $s$ with $1\le s\le n/2$
\begin{equation}
\Prob\bigl(D_{(s-m)}\le\theta\le D_{(n+1-s)}\bigr)\;\ge\;1-2\,\Prob(H\le s-1).
\label{eq:interval}
\end{equation}
Both limits are finite if and only if $m<s$.
\end{proposition}

At least $\lceil N/2\rceil$ of the $N$ contrasts lie on each side of $\theta$, with ties counted on both sides. In a complete sample the chance that fewer than $s$ fall on a given side is therefore at most $\Prob(H\le s-1)$, and the interval from the $s$th smallest to the $s$th largest value covers $\theta$ with at least the stated probability. Filling in $m$ unknown values can move the $s$th smallest no lower than $D_{(s-m)}$ and the $s$th largest no higher than $D_{(n+1-s)}$, the positions reached when every missing contrast is placed first or last (online Appendix A). An infinite limit means that the data set no bound on that side. We take the largest $s$ with coverage of at least 95\%, which gives $s=7$ in the top 50 ($n=20$, $N=50$) and $s=23$, 22 and 22 in the rest of the tail of Fornax, North and South ($n=60$). Ignoring sampling error, the same filling bounds the sample median $\hat\theta$ itself, and that range is finite when $m<n/2$. For the share of pairs with $D_j>0$ in a stratum, we use test inversion for a finite population \citep{buonaccorsi1987}. We count every missing pair against the candidate and invert a one sided hypergeometric test at the 5\% level. Each statement holds over repeated draws within its own stratum, with no adjustment for the six strata.

\subsection{How a quality rule reshapes the tail}
Let $Y=\Delta-u>0$ be the excess of a galaxy above the threshold. An excess of 0.30 dex means a radius about twice the radius at the threshold for the same mass and redshift. A standard model for excesses above a high threshold is the generalized Pareto distribution \citep{pickands1975,davison1990,coles2001}, with scale $\sigma>0$ and shape $\xi$. Its survival function gives the probability that the excess is larger than $y\ge0$,
\begin{equation}
\Prob(Y>y)=1-F_Y(y) =
\begin{cases}
(1+\xi y/\sigma)^{-1/\xi}, & \xi\ne0,\\[2pt]
\exp(-y/\sigma), & \xi=0,
\end{cases}
\label{eq:gpd}
\end{equation}
where $F_Y$ is the distribution function of $Y$. The shape separates heavy tails ($\xi>0$) from the exponential tail ($\xi=0$) and from tails with a finite end point ($\xi<0$). In the last case the formula holds up to $y=-\sigma/\xi$, and the probability is zero beyond that point. Both parameters are estimated by maximum likelihood.

Suppose now that a rule keeps some galaxies and rejects others. Let $K=1$ if a galaxy is kept and $K=0$ if it is rejected, and write $\pi(y)=\Prob(K=1\mid Y=y)$ for the fraction kept among the galaxies with excess $y$. If $f_Y$ is the density of $Y$ and a positive fraction of the tail is kept, the weighted distribution of \citet{patil1978} gives the density of the kept excesses,
\begin{equation}
f_{\pi}(y)=\frac{\pi(y)f_Y(y)}{\int_0^\infty\pi(t)f_Y(t)\,dt} .
\label{eq:thinned}
\end{equation}
Two rules with the same $\pi$ therefore give the same distribution of kept excesses, although they may keep different galaxies. Part (i) has an analogue under independent right truncation \citep{benchaira2016}. For the contrasting case of increasing power weights, see \citet{batsidis2024}. Part (ii) uses the standard limits for excesses \citep{balkema1974}.

\begin{figure*}[!tp]
\centering
\includegraphics[trim=0 5 0 5,width=\linewidth]{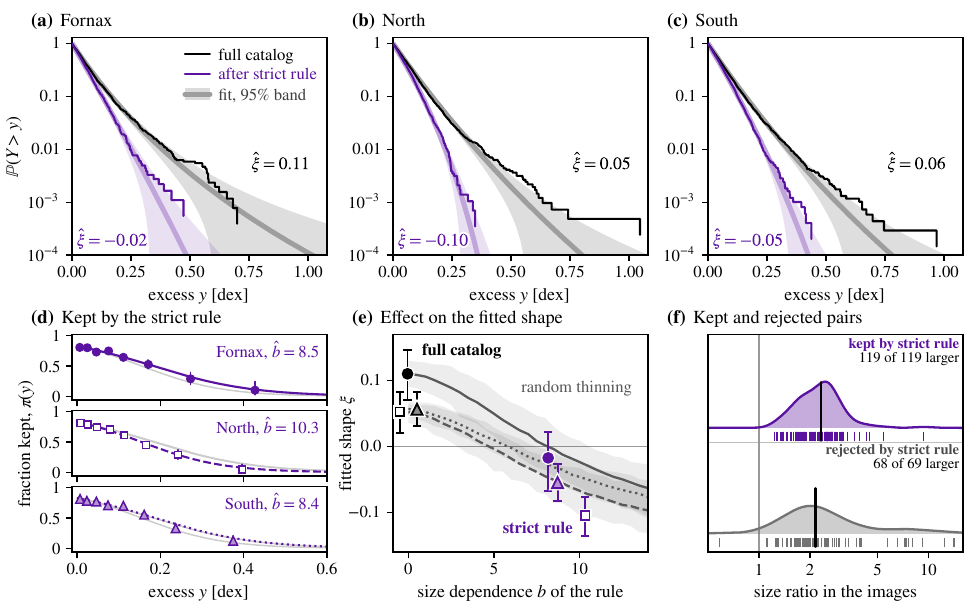}
\caption{Tail of the size residuals before and after the strict rule. (a--c) Empirical survival function of the excesses (steps), with the generalized Pareto fit (wide pale line) and its pointwise 95\% sampling band. (d) Fraction of galaxies kept by the strict rule in eight bins of excess, with 95\% intervals, and the logistic fit of each field with its slope $\hat b$. Thin grey curves repeat the fits of the other two fields. (e) Fitted shape after random thinning with slope $b$ (grey lines and 95\% ranges), compared with the estimates for the catalog and the strict rule and their 95\% intervals. Line styles and markers follow (d). Markers in (e) are moved slightly sideways where they would overlap. (f) Measured size ratio of the pairs whose candidate the rule keeps or rejects, with medians as black bars.}\label{fig:tail}
\end{figure*}

\begin{proposition}\label{prop:tail}
The distribution of the kept excesses depends on the rule only through $\pi$. If $Y$ follows {\upshape(\ref{eq:gpd})} with $\xi>0$, then {\upshape(i)} $\pi(y)\sim c\,y^{-\alpha}$ with $\alpha\ge0$ gives a kept tail of limiting shape $\xi/(1+\alpha\xi)$, and {\upshape(ii)} $\pi(y)\sim c\,e^{-by}$ with $b>0$ gives limiting shape $0$, for every such $\xi$.
\end{proposition}

With $\alpha=0$, part (i) shows that keeping the same fraction at every size leaves $\xi$ unchanged. If the fraction falls like a power of $y$, the limiting tail is lighter, and if it falls exponentially, the limiting shape is zero whatever $\xi$ was. Neither the catalog nor the kept list can show whether the rejected galaxies were bad fits or true giants, because both cases give the same $\pi$. We describe $\pi$ by a logistic curve,
\begin{equation*}
\log\frac{\pi(y)}{1-\pi(y)}=a-by ,
\end{equation*}
which falls like $e^{-by}$ at large $y$ when $b>0$. Proposition~\ref{prop:tail} concerns very high thresholds. Our fits start at the 98th percentile, where the fitted shape can fall below the limit and be negative (online Appendix A, with the proofs). We therefore also ask what $\hat\xi$ would be if each galaxy of this catalog were kept at random with its fitted probability $\pi(y)$, and repeat this thinning 1000 times.

We compare the full catalog tail, the tail after the published morphological cuts of \citet{euclidq1quilley2026} on $\Re$, $n$ and axis ratio, and the tail after a strict rule. This rule rejects fits with $n$ at its upper limit, near an image edge, or above a limit on any of seven quality indicators, two of which contain $\Re$ (online Appendix E). Intervals for $\xi$ come from a spatial block bootstrap \citep[for an application to galaxy surveys, see][]{norberg2009}. We use 1000 draws of sky tiles half a degree wide, with the threshold held fixed and the same tiles in every sample.

\section{Results}\label{sec:results}
\subsection{Candidates are larger, by an uncertain amount}
The candidate is always the galaxy drawn from the tail, whatever its radius on the image. Of the 480 images, 479 could be retrieved. Usable radii exist for 201 candidates and 225 controls. We measured both members of 188 pairs, and in 187 of these pairs the candidate is larger. Even if every incomplete pair went the other way, the candidate would win in 78\% of the 240. Below the top 50 (Table~\ref{tab:pairs}) all 157 complete pairs favor the candidate, and the 95\% lower limit for the median ratio, which allows for both sampling and missing radii, is about 1.8 or more in each field.

Among complete pairs the median catalog ratio jumps from 2.73 below the top 50 to 6.47 inside it, whereas the images give 2.26 and 2.16 (Figure~\ref{fig:pairs}a). The aperture alone could produce most of this gap. If every fit were exact, the same measurement would give 2.43 (95\% range 2.31 to 2.56) below the top 50 and 2.68 (2.39 to 3.17) inside it, or 2.36 (2.03 to 2.85) when the model takes its total flux from the catalog. The observed 2.16 is below the first range and inside the second. The largest fits place much of their light in outskirts fainter than the noise. The aperture stops before reaching them, so the expected ratio stays near 2.7 even where the catalog ratio is much larger. There the aperture can hardly tell a correct radius from one that is too large, and the medians at the top neither confirm the catalog radii nor refute them.

For single galaxies, agreement with the catalog breaks down in the top 50. We find $|E_i|<0.1$ for 214 of 225 controls (95\%) and for 143 of 167 candidates below the top 50 (86\%), but for only 14 of 34 in the top 50 (41\%; Figure~\ref{fig:aperture}f).

Missing radii also concentrate at the top (Figure~\ref{fig:pairs}b). Only 31 of 60 pairs (52\%) are complete in the top 50, against 157 of 180 (87\%) below it. In the top strata of North and South more than half of the pairs are incomplete, so the median could lie anywhere and even the sign of $\theta$ is undetermined. With exact fits we would expect a usable radius for 38 to 45 of the 60 candidates in the top 50, depending on the brightness of the model, and we have 34. Within the candidates, $\Re$ alone predicts which ones fail better than chance (online Appendix F). Whatever the missing values, a ratio above two holds for 57 to 70\% of pairs below the top 50 and for 28 to 77\% inside it (Figure~\ref{fig:pairs}c).

The ordering is less stable when the aperture ignores the size of the galaxy. With a fixed radius of 8 arcsec, more than three times the usual outer radius of a control, the order reverses in 18 of 176 comparable pairs (10\%). Measuring the sky from 16 instead of 14 arcsec reverses none of 183 (online Appendix D).

\begin{table*}[!tp]
\centering
\footnotesize\tablecaptionskips
\caption{Fitted tail shape $\hat\xi$ in each field, with 95\% intervals from the tile bootstrap. Excesses counts the galaxies above the threshold in the three fields together. Change is the strict rule minus the catalog, with the same resampled tiles in both fits. The simulation keeps catalog galaxies at random with the size dependence of the strict rule and gives the median and central 95\% range of 1000 repetitions.}\label{tab:tail}
\setlength{\tabcolsep}{5pt}
\begin{tabular*}{\linewidth}{@{\extracolsep{\fill}}lrccc@{}}\toprule
Sample & Excesses & Fornax & North & South\\\midrule
Catalog & 13,603 & $0.11$ $(0.07,\,0.15)$ & $0.05$ $(0.02,\,0.08)$ & $0.06$ $(0.03,\,0.08)$\\
Published cuts & 12,257 & $0.09$ $(0.04,\,0.14)$ & $0.02$ $(-0.01,\,0.05)$ & $0.04$ $(0.01,\,0.06)$\\
Strict rule & 9686 & $-0.02$ $(-0.07,\,0.02)$ & $-0.10$ $(-0.14,\,-0.08)$ & $-0.05$ $(-0.08,\,-0.03)$\\\midrule
Change & & $-0.13$ $(-0.18,\,-0.08)$ & $-0.16$ $(-0.19,\,-0.12)$ & $-0.11$ $(-0.14,\,-0.08)$\\
Simulation & & $-0.01$ $(-0.04,\,0.03)$ & $-0.07$ $(-0.11,\,-0.04)$ & $-0.03$ $(-0.06,\,-0.01)$\\\bottomrule
\end{tabular*}
\end{table*}

\subsection{How the strict rule changes the tail index}
The catalog tail has positive $\hat\xi$ in all three fields, the published cuts lower it slightly, and after the strict rule the estimates are negative (Table~\ref{tab:tail}; Figure~\ref{fig:tail}a--c). With the same resampled tiles in both fits, the strict rule lowers $\hat\xi$ by 0.11 to 0.16, and the interval for this change excludes zero in every field. After the rule, the interval for $\hat\xi$ in Fornax includes zero, and at higher thresholds the sign is stable only in North (online Appendix E). The fits also fall short at the far end of the catalog, where 47 excesses pass 0.5 dex and 28 are expected.

In the model, a negative shape means that sizes have an upper limit, but Proposition~\ref{prop:tail} offers another explanation, a rule that rejects large values more often. The strict rule keeps about 80\% of galaxies just above the threshold and 5 of the 96 (5\%) beyond $y=0.4$ dex (Figure~\ref{fig:tail}d), with slopes $\hat b$ of 8.5, 10.3 and 8.4 per dex. When we thin the catalog at random with these probabilities, ignoring every quality indicator, the fitted shape falls to $-0.01$, $-0.07$ and $-0.03$ (Figure~\ref{fig:tail}e). The rule itself gives estimates inside the 95\% range of this experiment, well inside it in Fornax and near its lower end in North and South, where 34 and 31 of the 1000 repetitions fall as low as the rule. Size dependence alone therefore accounts for most of the change. Part of that dependence is built into the rule, because two of its indicators contain $\Re$.

The strict rule keeps only 9 of the 150 galaxies in the three top 50 lists. It discards 100 of our 240 candidates, including 54 of the 60 from the top 50. Both radii exist for 69 of these pairs (Figure~\ref{fig:tail}f). The candidate is larger in all 40 below the top 50, with median ratio 2.19, and in 28 of 29 inside it, with 2.11. All 119 complete pairs whose candidate is kept favor the candidate, with median ratio 2.32. The rule does identify fits that disagree with the image, since $|E_i|<0.1$ for 39 of its 75 measurable rejects (52\%), against 118 of the 126 measurable candidates it keeps (94\%). The two candidates of Figure~\ref{fig:aperture}b, both rejected, show the two cases. The first measures 1.07 arcsec, within 0.1 dex of the 1.31 arcsec expected from its fit, and the second 3.43 arcsec against an expected 1.28 arcsec. Both are more than twice the size of their controls. Nearly all the rejects that we can measure are larger than their controls, so the rule also discards galaxies that are large in the images, whether or not their catalog radius is right.

\section{Discussion}\label{sec:discussion}
Galaxies in the upper 2\% of catalog size are larger than comparable galaxies in nearly every pair that we can measure. Below the top 50 the typical ratio is at least about 1.8 for any value of the missing radii. In the top 50 the images do not settle it, because the expected ratio stays near 2.7 and 26 of 60 candidates (43\%) have no radius. The limits there include a ratio of one in every field.

The fitted shapes describe this catalog, this selection and this threshold, and should not be read directly as a physical property of galaxies. The raw tail includes fits that disagree with the image by a factor of two or more, and the filtered tail has lost most of its largest members. Of the rejected candidates that we could compare, 68 of 69 are larger than their controls.

Both measurements use the same exposures, so light from an undetected neighbor can enlarge both radii (online Appendix D). Mass, redshift and catalog size also share one source. The simulations approximate the point spread function by a single Gaussian, although it can vary across the sky. The new Euclid release, which we did not use, returns to the same three fields with deeper images and a revised fitting pipeline \citep{euclidaussel2026dr1,kummel2026dr1}, so the 29 incomplete pairs at the top could be measured again.

For anyone who cleans a catalog before fitting its tail, we suggest plotting $\pi(y)$ first. If it falls with size, part of the fitted index comes from the rule, and the rejected objects should be measured again, with bounds for those still missing. That second measurement needs a simulated reference of its own. Without one, the drop from 6.47 to 2.16 in the top 50 could be mistaken for proof that the catalog radii are three times too large. With one, the aperture alone can explain most of it.

\section*{Supplementary Materials}

The online supplement contains proofs, selection cuts, the measurement algorithm and robustness tests. An archive holds the code and all measurements.

\section*{Data Availability Statement}

Euclid Q1 images and catalogs are public \citep{euclidq1data2025}. This work has made use of the Euclid Q1 data from the Euclid mission of the European Space Agency (ESA), 2025, \url{https://doi.org/10.57780/esa-2853f3b}. Image credit: ESA/Euclid/Euclid Consortium/NASA. This work has made use of data from the ESA mission Gaia (\url{https://www.cosmos.esa.int/gaia}), processed by the Gaia Data Processing and Analysis Consortium (DPAC, \url{https://www.cosmos.esa.int/web/gaia/dpac/consortium}). Funding for the DPAC has been provided by national institutions, in particular the institutions participating in the Gaia Multilateral Agreement.







\FloatBarrier
\setlength{\bibsep}{3pt}
\bibliographystyle{asa}
\bibliography{refs}
\end{document}